\documentclass[sigconf]{acmart} 

\renewcommand\footnotetextcopyrightpermission[1]{} %
\AtBeginDocument{%
  }

\copyrightyear{2027}
\acmYear{2027}
\setcopyright{cc}
\setcctype{by}
\acmConference[CHI EA '27]{Proceedings of the Extended Abstracts of the 2027 CHI Conference on Human Factors in Computing Systems}{May 10--14, 2027}{Pittsburgh, PA, USA}
\acmBooktitle{Proceedings of the Extended Abstracts of the 2027 CHI Conference on Human Factors in Computing Systems (CHI EA '27), May 10--14, 2027, Pittsburgh, PA, USA}
\acmDOI{10.1145/3856832.3871988}
\acmISBN{979-8-4007-3073-3/2027/05}

\definecolor{cBLUE}{HTML}{3282B8}
\definecolor{cGREEN}{HTML}{60A561}
\definecolor{cORANGE}{HTML}{FA824C}
\definecolor{cYELLOW}{HTML}{f0C808}
\definecolor{cLightGrey}{HTML}{CECECE}
\definecolor{cRED}{HTML}{ED1B23}

\definecolor{cNatureORANGE}{HTML}{EAAA60}
\definecolor{cNatureRED}{HTML}{E68B81}
\definecolor{cNaturePURPLE}{HTML}{B7B2D0}
\definecolor{cNatureBLUE}{HTML}{7DA6C6}
\definecolor{cNatureGREEN}{HTML}{84C3B7}

\usepackage{booktabs}
\usepackage{tabularx}

\begin{document}

\title{A Multimodal Interaction Design Agenda for Future Remote Patient Care Technologies}


\author{Menglin Zhao}
\affiliation{%
  \institution{Northeastern University}
  \city{Boston}
  \state{Massachusetts}
  \country{USA}}
\email{zhao.mengl@northeastern.edu}

\author{Jingfei Huang}
\affiliation{%
  \institution{Northeastern University}
  \city{Boston}
  \state{Massachusetts}
  \country{USA}}
\email{huang.jingfe@northeastern.edu}

\author{Zhihan Jiang}
\affiliation{%
  \department{Department of Biomedical Informatics}
  \institution{Columbia University}
  \city{New York}
  \state{New York}
  \country{USA}}
\email{zj2445@cumc.columbia.edu}

\author{Wanda Pratt}
\affiliation{%
  \institution{University of Washington}
  \city{Seattle}
  \state{Washington}
  \country{USA}}
\email{wpratt@uw.edu}

\author{Xuhai "Orson" Xu}
\affiliation{%
  \department{Department of Biomedical Informatics}
  \institution{Columbia University}
  \city{New York}
  \state{New York}
  \country{USA}}
\email{xx2489@columbia.edu}

\author{Zhan Zhang}
\affiliation{%
  \institution{Pace University}
  \city{New York}
  \state{New York}
  \country{USA}}
\email{zzhang@pace.edu}

\author{Dakuo Wang}
\authornote{Corresponding author.}
\affiliation{%
  \institution{Northeastern University}
  \city{Boston}
  \state{Massachusetts}
  \country{USA}}
\email{d.wang@northeastern.edu}

\renewcommand{\shortauthors}{Zhao et al.}


\renewcommand{\shortauthors}{Zhao et al.}

\begin{abstract}

Remote patient care requires patients, caregivers, and clinicians to coordinate when patients rest at home. HCI researchers have explored and designed wearables, phone-based sensing, and conversational agents for this care, but each often addresses a single stage of the care pathway with limited consideration of how its output reaches the next person who must act on it. We call this pattern design fragmentation. This workshop establishes a foundational design agenda for multimodal remote care technologies that span the full pathway from data collection through clinical interpretation to coordinated action. Bringing together HCI researchers, designers, and practitioners, we will identify where designs fragment care, articulate how technologies can connect stakeholders, and set design priorities for combining modalities while addressing AI trustworthiness, privacy, and control. Across two in-person sessions, participants will present their work and join theme-based discussion tables, producing design concepts and a co-authored white paper.

\end{abstract}




\begin{teaserfigure}
\includegraphics[width=\textwidth]{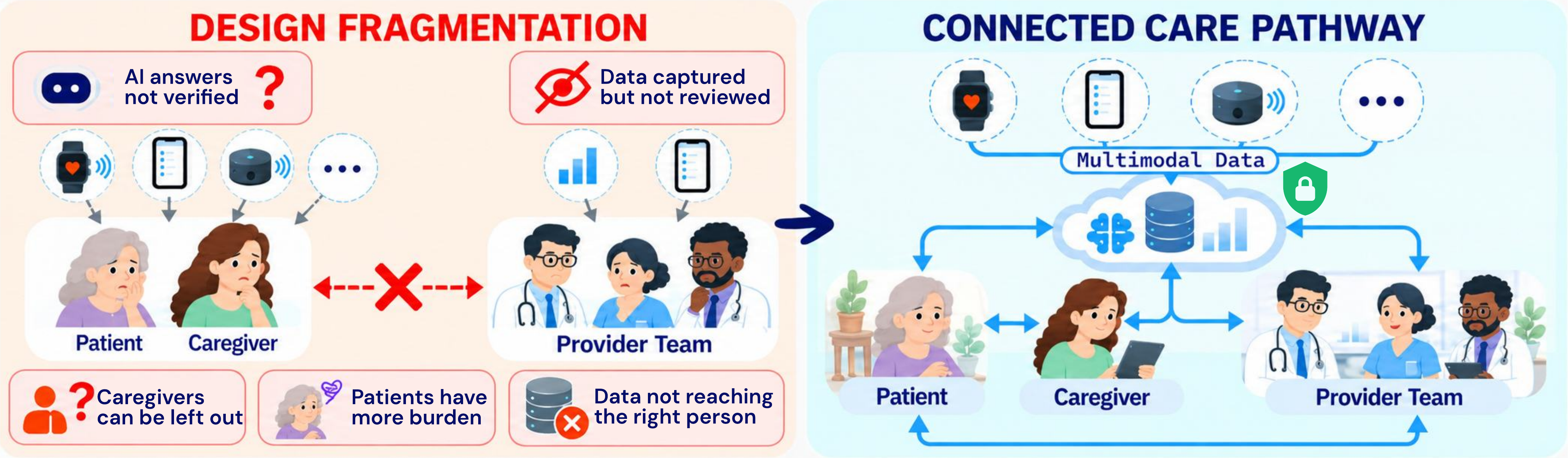}
  \caption{This figure contrasts fragmented remote care design with an envisioned connected pathway linking patients, caregivers, and clinicians through multimodal data for coordinated, actionable, and continuous care.}
 \label{fig:teaser}
 \Description{A two-panel illustration contrasting fragmented design with a connected care pathway in remote patient care. The left panel, titled "Design Fragmentation," shows patients, caregivers, and healthcare providers receiving data from multiple disconnected technologies, including smartwatches, mobile applications, and voice assistants. A red cross and broken arrows between patients and caregivers and the provider team indicate disrupted information flow. Five challenges are highlighted: AI answers are not verified, captured data are not reviewed, caregivers can be left out, patients experience greater burden, and data do not reach the right person. An arrow points toward the right panel, titled "Connected Care Pathway," where data from multiple devices are integrated into a shared infrastructure containing AI, data storage, and analytics, with a lock icon representing data security. Bidirectional blue arrows connect the patient, caregiver, provider team, and shared data infrastructure, illustrating coordinated information exchange and collaboration across the remote patient care pathway.}
\end{teaserfigure}


\maketitle

\section{Motivation and Goals}
\label{sec:motivation}

Remote patient care poses substantial challenges for patients, caregivers, and clinicians~\cite{walker2019expectations,west2018barriers}.
Patients and their caregivers often leave the hospital with incomplete understanding of their care instructions~\cite{pollack2016closing, zghab2024sink}.
Immediately after returning home, patients and caregivers must manage daily care tasks, such as using medical equipment, taking medications, and performing wound care~\cite{yao2026postsurgery,silverstein2025}, often without sufficient knowledge to interpret symptoms, determine what to monitor, or decide when action is needed~\cite{miller_partners_2016,wittenberg-lyles_using_2013}.
With follow-up visits often scheduled weeks apart, clinicians may remain unaware of health problems that patients do not report~\cite{colorectalhome2023, yao2025modality}.
Such problems move beyond physical well-being; for instance, emerging mental health symptoms can go undetected among youth recovering from concussion when clinicians rely on patients' recollections during infrequent visits~\cite{yao2025modality}.
In response, HCI researchers have designed a growing range of remote patient monitoring (RPM) technologies, including wearable and phone-based sensing systems~\cite{yao2025modality,wu2025cardioai,goel2016spirocall}, smartphone-based documentation tools, and conversational agents (CAs) powered by large language models that conduct health check-ins and support asynchronous patient-clinician communication~\cite{recover2025,mahmood2025voice,yang2024talk2care}.

Each of these contributions addresses a valuable piece of the remote care puzzle; however, the technology is often designed for one point in the remote care pathway with limited consideration of how its output reaches the next person in the care-providing teams, connects and engages all stakeholders, and is eventually translated into patient outcomes. 
Such a pattern reflects the \textit{design fragmentation} across the technology design of remote patient care, which shows the tendency to optimize individual stages of remote care in isolation, when effective care depends on information flowing across stakeholders, roles, and time~\cite{amir2015care,lee2012loosely,bhat2023halfdoctors,reddy2002finger,nikkhah2022family} to produce meaningful changes in patient outcomes~\cite{pollack2016closing,miller2016partners, yao2026postsurgery}.
To illustrate, a wearable that captures high-quality data produces limited benefit if clinical teams lack the time or interface support to review it~\cite{drew_insights_2014,long2026portal,calota2024puzzle}. 
A conversational agent that answers patient questions provides value when clinicians can verify those answers, and without the verification, clinicians may restrict the system to data collection~\cite{recover2025,ramjee2025cataractbot,xu2024hallucination}.
An RPM system that collect all data from patients to clinicians overlooks caregivers who could act on relevant information immediately, while introducing tensions around privacy and control~\cite{zeng_end_2017,geeng_whos_2019,alshehri_exploring_2023}.
Recent advances in AI and multimodal sensing have accelerated remote patient care research considerably. 
Yet each new technology risks reproducing this design fragmentation at greater scale. As more data is collected, there is limited guarantee that it reaches the right person. Similarly, as more AI responses are generated, few are integrated into clinical workflows. Similarly, as RPM technologies collect increasingly multimodal data, less attention has been paid to their cumulative burden on patients~\cite{liaqat2024promoting,epstein_lived_2015,clawson_no_2015}.
The rapid pace of these advances makes it urgent for the HCI community to establish a shared design framework before these promising but disconnected technologies become entrenched as the default approach.

Our workshop brings together HCI researchers, designers, and practitioners to develop a shared design agenda for remote care technologies that accounts for the full pathway from data collection through clinical interpretation to coordinated action. 
We use \textit{multimodal interaction} to refer to how these technologies collect information from and communicate with patients, caregivers, and clinicians across multiple input and output modalities. Specifically, participants will work together to:

\begin{enumerate}
\item identify where current designs fragment the care pathway by optimizing individual stages without accounting for how information reaches the next stakeholder who must act,
\item articulate how remote care technologies can connect patients, caregivers, and clinicians so that collected data flows to the right person in an actionable form,
\item translate these requirements into design priorities for selecting and combining modalities across information collection, interpretation, presentation, and response, and
\item examine the risks that arise when multiple stakeholders share a connected care system, including tensions around AI trustworthiness, data privacy, and control over information.
\end{enumerate}

\section{Themes}
\label{sec:theme}

Each theme corresponds to a point in the care pathway where the design fragmentation issue is most critical, ordered from the moment data enters the system through to the cross-cutting question of who controls information across all stages. 
In the second session of our workshop, the first four themes define the discussion tables described in Section~\ref{sec:activity}.

\textbf{Balancing Data Richness Against Downstream Burden.} 
Each added modality collected by technologies enriches the clinical picture but increases patient effort and clinical review work, and technologies designed to maximize data quality at collection rarely account for whether downstream stakeholders can absorb what is collected. 
\textit{Which modalities burden patients least at different points in illness or recovery? How can RPM technologies adapt their collection strategy as a patient's condition changes while keeping the effort sustainable for all parties?}

\textbf{Weighing the Adoption and Risks of Patient-Facing AI.} 
AI-powered systems can address real gaps in care access by answering patient questions when clinicians are unavailable, but their outputs are often prone to harmful content, disconnected from the specific patient profile, and misaligned with the clinical workflows.
\textit{Which tasks can patients safely delegate to AI, and how far should its guidance extend, from restating care instructions to evaluating symptoms? When should these systems defer to clinicians, and how can that handoff be designed so that patient concerns reach the clinical team in a form that supports timely follow-up?}

\textbf{Turning Multimodal Data into Actionable Understanding.} Collected data must reach each person in a form matched to their role and decision-making needs, but current interfaces are typically designed for one audience without accounting for the distinct requirements of nurses who monitor daily, physicians who adjust treatment, and caregivers who manage tasks at home. 
\textit{How can data from different modalities be summarized so that clinicians quickly identify what needs attention? How should the level of detail, timing, and modality of data presentation differ across these roles?}

\textbf{Coordinating Roles and Handoffs Across Care Stakeholders.} 
Even when data is collected and presented effectively, coordination fails when no one knows who should act on new information. Current remote care systems route nearly all data to clinicians, treating care as a two-party exchange and overlooking caregivers who manage daily tasks and nurses who absorb the triage work.
\textit{Which aspects of RPM use should involve caregivers, from taking measurements to receiving alerts? How can RPM technologies make responsibilities visible so that information does not stall at any handoff in the pathway?}

\textbf{Governing Health Data in Shared Homes.} Privacy and control questions cut across every stage of the pathway, as RPM collects sensitive data where multiple people share one system and consent mechanisms rarely extend beyond the device owner. 
\textit{How can users control what others see in each modality? What should RPM technologies share with caregivers while respecting patient autonomy, and how should AI agents handle requests for secrecy that affect safety?}

\section{Workshop Structure and Activities}
\label{sec:activity}

Our workshop will run as two consecutive 90-minute sessions (Table~\ref{tab:workshop-schedule}), targeting about 80 participants, with approximately 40 seats reserved for authors of accepted submissions (at most two per submission) and the remaining seats for walk-in participants. The first session focuses on knowledge sharing and the second on design of multimodal interactions for remote patient care.

\subsection{Pre-Workshop Plan}

\textbf{Submission Plan.} Participants can submit either a position paper (2-4 pages, ACM single-column format) or a case study describing a remote care situation, the technology involved, and the challenges that arose. 
Each submission will be reviewed by at least two program committee members. 
Among the accepted submissions, organizers will select four to five for community highlight talks, and all accepted work will be displayed as one-page posters during the gallery walk and posted on the workshop website one week before the conference.

\textbf{Scenario Card.} In parallel, organizers will prepare scenario cards for the design activities in the second session. 
Each card describes a concrete care situation involving patients, caregivers, and clinicians and one critical moment that needs to be addressed, leaving the design strategy open. 
We will create 6-8 scenario cards and will allow participants to create their own.

\textbf{Communication and Advertising Channels.} To reach participants with diverse backgrounds, we will advertise through the workshop website, social media, and \textbf{mailing lists} of related communities (CHI, CSCW, IUI, AMIA, ACM Interactive Health), supported by a \textbf{Discord Channel} for ongoing communication.

\textbf{Accessibility.} All digital materials, including accepted papers, scenario cards, and design worksheets, will be posted on the workshop website in accessible formats before the event. Presenters will be guided to use high-contrast slides and to verbally describe key visual content. We will arrange captioning or sign language interpretation on request.

\subsection{Workshop Schedule}

As shown in Table~\ref{tab:workshop-schedule}, the first session combines a keynote, panel, and community highlights, and the second session consists of two design activities followed by group synthesis.

\textbf{Introduction.} Organizers introduce the goals, the five themes, and the design fragmentation problem that motivates the agenda.

\textbf{Keynote.} A 25-minute keynote followed by 10 minutes of audience questions will reflect on how patients, caregivers, and clinicians experience remote care and how emerging technologies may change those experiences. We have reached out to Lena Mamykina (Columbia University), whose research on individual and collective sensemaking in health management and coordination of work in clinical teams connects directly to the workshop's focus on designing connected care pathways.

\textbf{Panel Discussion.} A panel on the tentative topic \textit{What Should Stay Human in Remote Patient Care?} brings together four researchers who approach remote care from different directions: Timothy Bickmore, Xuhai (Orson) Xu, Svetlana Yarosh, and Eun Kyoung Choe.
The moderator opens with a probing question, and panelists engage in open discussion for the first 20 minutes. 
In the last 10 minutes, the floor opens to audience questions.

\textbf{Community Highlights.} Authors of four to five selected submissions each present their work in three minutes, followed by a joint five-minute Q\&A.

\textbf{Gallery Walk (coffee break).} Authors of all accepted submissions display one-page posters on available wall space, and participants talk with authors and leave questions on sticky notes.

\textbf{Table Formation.} Authors sit at tables based on their designated themes. A facilitator at each table guides discussion and takes notes.


  

\begin{table}[!tp]
\centering
\small
\setlength{\tabcolsep}{3pt}
\begin{tabularx}{\columnwidth}
{@{} l l >{\raggedright\arraybackslash}X @{}}
\toprule
\textbf{Session} & \textbf{Time} & \textbf{Activities} \\
\midrule
Session 1
  & 0:00 -- 0:05 & \textbf{Introduction} \\
  & 0:05 -- 0:40 & \textbf{Keynote with Q\&A} 
  (Wanda Pratt, University of Washington, \textit{tentative}) \\
  & 0:40 -- 1:10 & \textbf{Panel discussion with live audience polling}.
  \newline
  Topic (\textit{tentative}): 
  \textit{What Should Stay Human in Remote Patient Care?}
  \newline
  Panelists (\textit{tentative}): Timothy W. Bickmore, 
  Xuhai (Orson) Xu, Svetlana Yarosh, Eun Kyoung Choe \\
  & 1:10 -- 1:30 & \textbf{Community highlights and joint Q\&A} \\
\midrule
Break & & \textbf{Coffee break and gallery walk} \\
\midrule
Session 2
  & 0:00 -- 0:05 & \textbf{Table formation} by theme \\
  & 0:05 -- 0:25 & \textbf{First design activity}: 
  challenge identification and cross-table review \\
  & 0:25 -- 1:10 & \textbf{Second design activity}: 
  multimodal interaction design with scenario cards \\
  & 1:10 -- 1:30 & \textbf{Group pitches, synthesis, and closing} \\
\bottomrule
\end{tabularx}
\caption{Tentative workshop schedule.}
\label{tab:workshop-schedule}
\end{table}

\textbf{First Design Activity: Challenge Identification.} Each table reads its scenario card, discusses what makes the critical moment difficult for the patient, caregiver, and clinician, and writes down the most pressing challenges. 
For example, one card presents a patient who notices redness around her incision late at night, five days after colorectal surgery, while her daughter manages her medications and the surgical team will only see messages the next morning. Each table then spends five minutes reviewing a neighboring table's challenge list and adding missing items, after which lists return to their original tables.

\textbf{Second Design Activity: Multimodal Interaction Design.} Each table selects one challenge from its list and designs an interaction that addresses it. 
A worksheet asks the group to decide how each person should give and receive information, when the technology should answer patients or caregivers directly, when it should only collect information, and when it should hand off to a clinician. Before finishing, each table identifies the main risks of its design and proposes how it could be evaluated with patients, caregivers, and clinicians.

\textbf{Group Presentations, Synthesis, and Closing.} A representative from each table presents its design in a 180-second pitch while organizers record recurring challenges, modality choices, and evaluation questions on a shared board. 
Organizers close with a synthesis connecting the group outputs to the five themes and identifying priorities for a white paper.

\subsection{Post-Workshop Plans}

The organizers will lead a white paper laying out a multimodal interaction design for remote patient care, drawing on insights from the keynote, panel, and design activities, for submission to an appropriate venue.
Workshop participants who are willing to contribute will join the effort as co-authors. 
We will share an outline with all participants and hold virtual follow-up meetings to support collaborative drafting. 
Accepted submissions will be compiled into non-archival proceedings on arXiv with authors' consent. 
The workshop website will remain online as a repository of scenario cards, worksheets, and group outputs.

\section{Organizers}
\label{sec:organizers}

\textbf{Menglin Zhao} is a second-year Ph.D. student in the Human-Centered AI lab at Northeastern University. Her first- and co-first-authored CHI 2026 papers study multimodal RPM and AI-supported technologies for serious illness and post-surgical care. Moreover, she brings an industry-informed perspective on user-centered experience design.

\textbf{Jingfei Huang} is a first-year Ph.D. student in the Human-Centered AI lab at Northeastern University, with a Master's degree in Design Engineering from Harvard University.
Her work brings design and computation together across multimodal interaction systems and has recently contributed to ACM CHI 2026 on multimodal spatial interfaces for writing and science communication.

\textbf{Zhihan Jiang} is a Postdoctoral Research Scientist in Biomedical Informatics at Columbia University. Her research focuses on human-AI co-sensemaking for health across ubiquitous computing, HCI, and health informatics. She builds multimodal AI systems that combine wearable sensing, visual analytics, and generative AI to turn health data into personalized action, including interactive analytics systems for profiling children's health. Her work earned CHI 2026 Honorable Mentions, and she led a tutorial on personal LLM health agents at UbiComp/ISWC 2026.

\textbf{Wanda Pratt} is a Professor in the Information School and an Adjunct Professor in Biomedical Informatics and Medical Education at the University of Washington, where she leads the iMed group. Her research in personal health informatics and HCI centers on understanding patients' work and designing patient-facing technologies for chronic illness, inclusion, and health equity. She is a Fellow of the American College of Medical Informatics.

\textbf{Xuhai "Orson" Xu} is a Faculty Researcher at Google Research and an Assistant Professor of Biomedical Informatics at Columbia University, where he leads the SEA Lab. At Google Health, he develops wearable foundation models and LLM systems that fuse sensor data with health records. His HCI and AI research models everyday behavior to support mental and physical health. He holds a Ph.D. from UW and has received over ten paper awards.

\textbf{Zhan Zhang} is an Associate Professor at Pace University's Seidenberg School of Computer Science and Information Systems, where he directs the Smart Health Lab and Human-Centered Design master's program. His research spans HCI, CSCW, and healthcare informatics, designing technologies that support decision-making and collaboration in emergency care. He uses smart glasses and AR for remote patient care guidance.

\textbf{Dakuo Wang} is an Associate Professor at Northeastern University, where he leads the Human-Centered AI Lab, and a Visiting Associate Professor at Stanford University. His research develops human-centered AI systems for health, education, and collaborative work. He is an ACM Distinguished Speaker and served as CHI 2023 Workshop Co-Chair.


\section{Call For Participation}

Multimodal remote care technologies, such as wearables, smartphone tools, and conversational agents, are expanding rapidly, but each is typically designed for one stage of the care pathway without accounting for how its output reaches the next person who must act on it. 
This in-person workshop brings together HCI researchers, designers, and practitioners to develop a shared design agenda that connects these fragmented efforts into coherent care pathways.

We welcome 2-4 page position papers or case studies (ACM single-column format, references excluded).
Submissions may address any aspect of multimodal interaction design for remote patient care, including balancing data richness against downstream burden, patient-facing AI adoption and risks, turning data into role-specific understanding, coordinating handoffs across care stakeholders, or governing health data in shared homes.
At least two program committee members will review each submission. Accepted work will appear on the workshop website and in non-archival arXiv proceedings. Submission deadline: February 12, 2027 (AoE). Notifications: March 12, 2027.

At least one organizer will attend in person. We expect approximately 80 participants.

\begin{acks}

This workshop is supported in part by the National Institutes of Health under Award Numbers $R01CA301579$, $R01HD120364$, $R01AI188576$, and $R01AG097565$. 
It is also supported in part by the National Science Foundation under Award Number $2615689$.
The content is solely the responsibility of the authors and does not represent the official views of the National Institutes of Health or the National Science Foundation.

\end{acks}

\newpage

\bibliographystyle{ACM-Reference-Format}
\bibliography{sample-base, software}

\end{document}